\documentclass[conference]{IEEEtran}
\IEEEoverridecommandlockouts
\usepackage{cite}
\usepackage{amsmath,amssymb,amsfonts}
\usepackage{algorithmic}
\usepackage{graphicx}
\usepackage{textcomp}
\usepackage{xcolor}
\usepackage{booktabs}
\usepackage{subcaption}
\usepackage{multirow}
\usepackage{tikz}
\usepackage{url}
\usepackage{enumitem}

\def\BibTeX{{\rm B\kern-.05em{\sc i\kern-.025em b}\kern-.08em
    T\kern-.1667em\lower.7ex\hbox{E}\kern-.125emX}}

\usepackage[
  per-mode=symbol,
  per-symbol=/,
  detect-all
]{siunitx}

\title{New Number Formats for DSP: A Case Study on FFT IP Cores in Optical OFDM Transceivers\thanks{This paper was partly funded by the German Federal Ministry of Research, Technology and Space as part of the project Open6GHub+ (16KIS2406).}}

\author{\IEEEauthorblockN{Lukas Krupp\IEEEauthorrefmark{1}, Gustavo Magalh\~aes Gomes De Souza\IEEEauthorrefmark{1}, Sani Nassif\IEEEauthorrefmark{2} and Norbert Wehn\IEEEauthorrefmark{1}}
\IEEEauthorblockA{\IEEEauthorrefmark{1}RPTU University Kaiserslautern-Landau, Kaiserslautern, Germany\\
\IEEEauthorrefmark{2}Radyalis LLC, Austin, TX, USA}}

\newcommand\copyrighttext{%
  \footnotesize \textcopyright{} 2026 IEEE. Personal use of this material is permitted. Permission from IEEE must be obtained for all other uses, in any current or future media, including reprinting/republishing this material for advertising or promotional purposes, creating new collective works, for resale or redistribution to servers or lists, or reuse of any copyrighted component of this work in other works.}
\newcommand\copyrightnotice{%
\begin{tikzpicture}[remember picture,overlay]
\node[anchor=south,yshift=10pt] at (current page.south) {\fbox{\parbox{\dimexpr\textwidth-2\fboxsep-2\fboxrule\relax}{\copyrighttext}}};
\end{tikzpicture}%
}

\begin{document}

\maketitle

\copyrightnotice

\begin{abstract}
State-of-the-art digital signal processing (DSP) hardware is commonly optimized around fixed-point arithmetic. However, the success of reduced-precision floating-point arithmetic in deep learning accelerators motivates investigating whether similar benefits can be achieved for DSP. A number format cannot be assessed from arithmetic units alone, since its impact depends on architecture and application-level error tolerance. Therefore, this work presents a design space exploration methodology for DSP kernels that jointly evaluates number format, arithmetic-unit implementation, architecture, and application-level metrics. As a case study, we focus on fast Fourier transform (FFT) cores for a \SI{128}{\giga\bit\per\second} optical orthogonal frequency-division multiplexing (OFDM) transceiver. We evaluate custom 11- and 12-bit floating-point formats in partially and fully parallel architectures, combining post-layout area, power, and throughput results with OFDM bit error rate (BER) curves over a range of $\mathbf{E_b/N_0}$. In  \SI{12}{\nano\meter} FinFET, the floating-point cores draw up to 43.4\% less power than fixed-point cores with comparable BER at their respective maximum clock frequencies, at the cost of larger cell area. The fully parallel architecture meets the \SI{128}{\giga\bit\per\second} OFDM throughput requirement and draws up to 14.4\% less power at comparable BER. In matched streaming FFTs, custom operators reduce energy per transform by up to 91\% relative to state-of-the-art operators. The OFDM simulations also show that GPU-native 8-bit formats can support low modulation orders, e.g., 16-QAM.
\end{abstract}
\begin{IEEEkeywords}
low-precision arithmetic, custom floating point, fast Fourier transform (FFT) architectures, optical OFDM
\end{IEEEkeywords}

\section{Introduction}
Fixed-point arithmetic is widely used in efficient digital signal processing (DSP) hardware. Its low implementation cost, high throughput, and deterministic behavior make it attractive for performance-critical systems in communications and multimedia processing, where DSP kernels operate under strict power and latency constraints. In contrast, floating-point arithmetic provides a larger dynamic range and improved numerical robustness but is often considered too costly for highly optimized DSP datapaths.

Recent progress in deep learning accelerators has renewed interest in reduced-precision floating-point arithmetic. Formats such as BF16, FP8, and other narrow floating-point variants have shown that substantial gains in energy efficiency and throughput are possible when numerical precision is adapted to the application \cite{b1_verhelst}. This motivates the question of whether similar benefits can be achieved for classical DSP workloads, where arithmetic errors directly affect signal quality.

In recent work \cite{b2_prior}, we introduced a cross-layer co-design methodology that jointly considers numerical representations and application-level accuracy. We used this methodology to evaluate low-precision floating-point formats in a single-path delay-feedback (SDF) fast Fourier transform (FFT) for optical orthogonal frequency-division multiplexing (OFDM). That study focused on a fixed, fully serial FFT architecture, whose throughput may fall short of the application's requirements. To address this limitation, we extend the methodology into an application-aware design space exploration framework that evaluates combinations of numerical formats, arithmetic operator implementations, and hardware architectures. The framework enables the joint evaluation of how arithmetic choices affect application-level accuracy while identifying hardware architectures that satisfy implementation requirements.

In this paper, we make the following key contributions:
\begin{itemize}
\item A design space exploration of FFT architectures for a \SI{128}{\giga\bit\per\second} optical OFDM transceiver, comparing partially and fully parallel implementations in terms of post-layout area, power, clock frequency, and peak throughput.

\item A comparison of custom arithmetic operators with an adapted version of the PULP Platform's FPnew floating-point unit (FPU) \cite{b3_fpnew} in matched FFT cores to quantify the hardware cost of each arithmetic implementation.

\item A bit error rate (BER) evaluation of optical OFDM with low-precision floats present in state-of-the-art NVIDIA GPUs (FP16, MXFP8, and NVFP4) to determine which modulation orders each format can support.
\end{itemize}

To the best of our knowledge, this is the first FFT design space exploration for optical OFDM jointly considering reduced-precision floating-point formats, architectural parameters, application-level metrics, and implementation constraints.

\section{Related Work}
In recent years, research on custom number formats has been driven by deep neural networks (DNNs). Their tolerance to quantization noise allows formats such as BF16, FP8, and FP4 to replace higher-precision IEEE~754 formats in many operations, improving throughput and energy efficiency while preserving model accuracy \cite{b4_alsuhli}. Automated design flows have been proposed to optimize custom floating-point arithmetic for DNN workloads \cite{b5_milot}. FPGA-oriented high-level synthesis frameworks also support custom floating-point arithmetic, reducing resource usage in selected applications \cite{b6_truefloat,b7_ode}.

In classical DSP, quantization errors directly affect signal integrity, making application-level accuracy a criterion for precision selection. Adaptive-precision architectures use fixed-point arithmetic together with word-length optimization to reduce energy consumption \cite{b8_abdoli}. Unum-based approaches have been proposed for image edge detection and preprocessing in wireless MIMO detection \cite{b9_baerthel2024sorn}.
Our earlier work provided the first evaluation of custom floating-point operators in a DSP application that considered both application-level accuracy and hardware cost for a given architecture \cite{b2_prior}. The present work goes beyond that by varying the hardware architecture alongside the arithmetic format.

\section{Methodology}
\label{sec:method}

\begin{figure*}[htbp]
  \centering
  \includegraphics[width=0.7\linewidth]{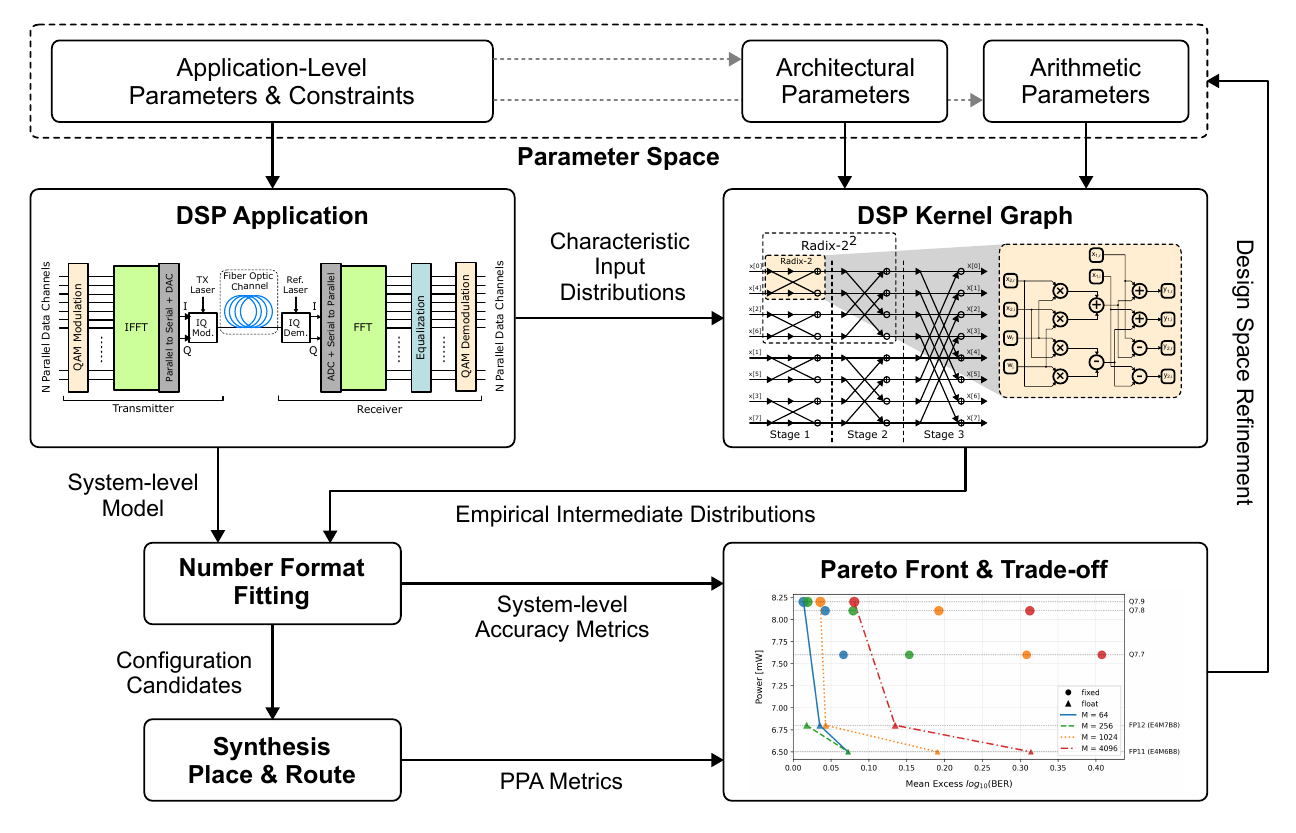}
  \caption{Cross-layer co-design methodology for number formats in digital signal processing systems.}
  \label{fig:method}
\end{figure*}

Fig.~\ref{fig:method} illustrates the proposed application-aware design space exploration methodology for DSP applications. The design space comprises three classes of parameters. Application-level parameters define the operating scenarios under evaluation. For optical OFDM, these include the modulation order, FFT size, data rate, and $E_b/N_0$ range. Arithmetic parameters specify the candidate number formats and the arithmetic units that implement them. Architectural parameters define how the DSP kernel is mapped to hardware, including the degree of parallelism and the pipeline organization. For the FFT, these parameters distinguish streaming implementations with different degrees of parallelism from a fully parallel implementation. The exploration determines which combinations of arithmetic and architectural parameters satisfy the application constraints under the selected operating conditions.

A system-level model generates input samples for the DSP kernel under the selected operating conditions. These samples are processed by an executable graph that represents the kernel's arithmetic operations and their data dependencies. In the optical OFDM case study, a transceiver model provides inputs to the FFT and inverse FFT (IFFT), whose graphs expose the arithmetic operations within each butterfly stage. Intermediate values are recorded at graph nodes during simulation to characterize the empirical distributions of the values encountered. These distributions inform the choice of representable range for the candidate number formats.

Candidate floating-point formats are fitted in two steps using the empirical value distributions and application-level simulations. Each format comprises one sign bit, $b_e$ exponent bits, $b_m$ fractional mantissa bits, and a configurable exponent bias $B$. A normalized value is represented as
\begin{equation}
    x = (-1)^S (1 + m) 2^{e-B},
\end{equation}
where $S$ is the sign bit, $e$ is the stored exponent, and $m$ is the fractional mantissa. The exponent width $b_e$ determines the span of representable exponents, the bias $B$ sets their position, and the mantissa width $b_m$ controls the spacing between values within each exponent interval. A format is denoted by $\mathrm{FP}\langle 1+b_e+b_m\rangle$ with parameters $\mathrm{E}\langle b_e\rangle\mathrm{M}\langle b_m\rangle\mathrm{B}\langle B\rangle$.
First, $b_e$ and $B$ are selected to match the representable magnitude range as closely as possible to the observed range of nonzero magnitudes. With the exponent parameters fixed, $b_m$ is varied to determine how mantissa precision affects application-level accuracy. Each candidate format is applied to the DSP kernel in the system-level model. For optical OFDM, accuracy is measured in terms of BER versus $E_b/N_0$.

For hardware evaluation, each candidate is instantiated in RTL with the selected architecture and arithmetic units. Synthesis and place-and-route (P\&R) provide area, power, and timing metrics. Finally, a Pareto analysis combines the hardware and application-level metrics to identify nondominated configurations and guide next iterations of the exploration.

\section{Case Study \& Experimental Setup}
\subsection{Optical OFDM Link}
High-capacity optical links serve data-center interconnects where aggregate bandwidth and energy per bit matter. OFDM is a candidate for high-data-rate links because it distributes information across orthogonal subcarriers and supports frequency-domain equalization \cite{b10_kahn,b11_kim}. The transmitter maps QAM symbols onto subcarriers and uses an IFFT to generate time-domain samples. The receiver uses an FFT before equalization and symbol decisions. These transforms account for a large fraction of the digital implementation cost \cite{b11_kim}. At fixed average symbol energy, a higher QAM order reduces the distance between neighboring constellation points. This makes arithmetic errors more consequential. Optical OFDM therefore provides a case study for evaluating how the choice of FFT arithmetic affects BER and which FFT architectures meet the resulting throughput requirements.

We implement a system-level model of a \SI{128}{\giga\bit\per\second} optical OFDM transceiver in OptiCommPy \cite{b12_opticommpy}. The model uses 256-point FFT and IFFT kernels and an additive white Gaussian
noise (AWGN) channel. Simulations use 1,000 OFDM frames, pilot-based frequency-domain channel estimation, and one-tap zero-forcing equalization. We evaluate
BER for 64-, \mbox{256-}, 1024-, and 4096-QAM. Table~\ref{tab:fft_throughput} summarizes the required transform rates for a \SI{128}{\giga\bit\per\second} payload, assuming that all 256 subcarriers carry data. For $M$-QAM with $N_{\mathrm{data}}$ data subcarriers, each OFDM symbol carries
$N_{\mathrm{data}}\log_2 M$ payload bits. The required transform rate therefore increases by a factor of $256/N_{\mathrm{data}}$ when the number of data subcarriers is reduced.

\begin{table}[h]
\centering
\caption{Required 256-point transform rates at \SI{128}{\giga\bit\per\second}
with all subcarriers carrying data}
\label{tab:fft_throughput}
\begin{tabular}{l r r}
\toprule
\textbf{Modulation} & \textbf{Bits/subcarrier} &
\begin{tabular}[c]{@{}r@{}}
  \textbf{Transform rate per side} \\
  \textbf{($\mathbf{10^6}$ transforms/s)}
\end{tabular} \\
\midrule
16-QAM   &  4 & 125.00 \\
32-QAM   &  5 & 100.00 \\
64-QAM   &  6 &  83.33 \\
256-QAM  &  8 &  62.50 \\
1024-QAM & 10 &  50.00 \\
4096-QAM & 12 &  41.67 \\
\bottomrule
\end{tabular}
\end{table}

The fixed-point configurations INT14 through INT16 use stage-wise scaling. We fit the unscaled custom floating-point formats FP11 (E4M6B8) and FP12 (E4M7B8) at 256-QAM. Each configuration uses its selected format throughout the FFT and IFFT and across all evaluated modulation orders. The FP32 FFT/IFFT provides the BER reference.

\subsection{Accuracy and Hardware Metrics}
For each arithmetic configuration and QAM order $M$, we simulate the OFDM transceiver over a sweep of $E_b/N_0$ and compare the resulting BER curve with that of the FP32 reference.
At operating point $\gamma_i = (E_b/N_0)_i$, we define the excess logarithmic BER of candidate $F$ as
\begin{equation}
\begin{aligned}
  \Delta_i
    &= \log_{10}\!\bigl(\mathrm{BER}_{\mathrm{F}}(\gamma_i)\bigr)
       - \log_{10}\!\bigl(\mathrm{BER}_{\mathrm{FP32}}(\gamma_i)\bigr).
\end{aligned}
\label{eq:delta}
\end{equation}
We compute the mean $\mu_\Delta$ and maximum $\Delta_{\max}$ over the operating points at which both measured BERs are nonzero \cite{b2_prior}. A positive $\Delta_i$ indicates a higher BER than the FP32 reference. The mean summarizes the BER difference across the included points on a logarithmic scale, and the maximum captures the largest observed difference. 

The hardware comparison includes two multi-path delay-feedback (MDF) FFTs with two (MDF2) and four (MDF4) parallel lanes, and a fully parallel FFT. The MDF architectures process multiple samples per cycle and use delay storage to share computation across cycles \cite{b13_garrido}. The fully parallel architecture processes all samples of a transform in parallel.
We perform synthesis and P\&R of the FFT implementations in a \SI{12}{\nano\meter} FinFET technology using Synopsys Design Compiler and IC Compiler~II. For each hardware configuration, we report post-P\&R area, maximum clock frequency $f_{\max}$, power at $f_{\max}$, peak throughput in transforms per second, and energy per transform. We compute the energy per transform by dividing the power at $f_{\max}$ by the sustained transform rate.

\section{Results}
\subsection{Communication Accuracy of Custom Number Formats}
Table~\ref{tab:joint}.A summarizes the BER-versus-$E_b/N_0$ results \cite{b2_prior} using the mean and maximum excess logarithmic BER relative to FP32. FP11 is closest to INT14 at 64-QAM and to INT15 at higher modulation orders. FP12 yields lower $\mu_\Delta$ and $\Delta_{\max}$ than INT15 at all modulation orders and approaches the accuracy of INT16 with four fewer bits per value.

\subsection{Accuracy-PPA Trade-off across FFT Architectures}
Table~\ref{tab:joint}.B reports the post-layout results for each architecture and numerical format. At matched formats, MDF4 delivers $1.6$--$2.0\times$ the throughput of MDF2 with $1.3$--$1.7\times$ the cell area and slightly lower energy. The throughput gain is smaller for the floating-point formats because their maximum clock frequencies fall from 433--440~MHz in MDF2 to 355--365~MHz in MDF4. Multiplexing and inter-lane routing may contribute to this drop. Both formats exceed 500~MHz in the fully parallel FFT. Across the evaluated formats, the fully parallel designs use one-sixth to one-eighth of the energy per transform of the MDF designs and occupy $16$--$31\times$ their area.

\begin{table*}[!t]
\caption{Communication accuracy and post-layout implementation metrics linked by numerical format.}
\label{tab:joint}
\centering
\footnotesize

\begin{tabular*}{\textwidth}{@{\extracolsep{\fill}}lrrrrrrrr@{}}
\toprule
\multicolumn{9}{@{}l}{\textbf{A. Excess Logarithmic BER relative to FP32}}\\
\addlinespace[2pt]
& \multicolumn{2}{c}{64-QAM} & \multicolumn{2}{c}{256-QAM}
& \multicolumn{2}{c}{1024-QAM} & \multicolumn{2}{c}{4096-QAM}\\
\cmidrule(lr){2-3}\cmidrule(lr){4-5}\cmidrule(lr){6-7}\cmidrule(lr){8-9}
Format & $\mu_\Delta$ & $\Delta_{\max}$ & $\mu_\Delta$ & $\Delta_{\max}$
       & $\mu_\Delta$ & $\Delta_{\max}$ & $\mu_\Delta$ & $\Delta_{\max}$\\
\midrule
INT14         & 0.0665 & 0.4260 & 0.1532 & 0.9353 & 0.3084 & 1.7889 & 0.4077 & 2.1288\\
INT15         & 0.0421 & 0.3979 & 0.0793 & 0.5677 & 0.1924 & 1.2759 & 0.3125 & 1.8296\\
INT16         & 0.0138 & 0.0969 & 0.0190 & 0.1165 & 0.0357 & 0.7097 & 0.0807 & 0.9983\\
FP11 (E4M6B8) & 0.0723 & 0.7792 & 0.0725 & 0.3865 & 0.1908 & 1.2492 & 0.3141 & 1.8921\\
FP12 (E4M7B8) & 0.0351 & 0.2632 & 0.0178 & 0.1946 & 0.0430 & 0.3979 & 0.1348 & 1.0000\\
\bottomrule
\end{tabular*}

\medskip
\begin{tabular*}{\textwidth}{@{\extracolsep{\fill}}llrrrrr@{}}
\toprule
\multicolumn{7}{@{}l}{\textbf{B. Post-layout Implementation Metrics}}\\
\addlinespace[2pt]
Architecture & Format & Cell area & $f_{\max}$ & Power at $f_{\max}$
             & Throughput & Energy/transform\\
             &        & (mm$^2$) & (MHz) & (mW)
             & ($10^6$ transforms/s) & (nJ/transform)\\
\midrule
MDF2            & FP11  & 0.0384 & 433.3 &  11.25 &   3.39 & 3.32\\
                & FP12  & 0.0445 & 439.6 &  12.05 &   3.43 & 3.51\\
                & INT14 & 0.0301 & 564.0 &  14.28 &   4.41 & 3.24\\
                & INT15 & 0.0342 & 582.1 &  16.56 &   4.55 & 3.64\\
                & INT16 & 0.0365 & 566.3 &  18.48 &   4.42 & 4.18\\
MDF4            & FP11  & 0.0631 & 364.6 &  16.51 &   5.70 & 2.90\\
                & FP12  & 0.0762 & 355.1 &  18.46 &   5.55 & 3.33\\
                & INT14 & 0.0397 & 565.3 &  24.43 &   8.83 & 2.77\\
                & INT15 & 0.0453 & 555.2 &  29.15 &   8.68 & 3.36\\
                & INT16 & 0.0480 & 550.4 &  28.95 &   8.60 & 3.37\\
Fully parallel  & FP11  & 1.1517 & 504.0 & 214.89 & 504.00  & 0.43\\
                & FP12  & 1.3759 & 508.1 & 257.57 & 508.10  & 0.51\\
                & INT14 & 0.6460 & 597.0 & 257.16 & 597.00  & 0.43\\
                & INT15 & 0.7308 & 548.2 & 251.18 & 548.20  & 0.46\\
                & INT16 & 0.7779 & 572.4 & 286.87 & 572.40  & 0.50\\
\bottomrule
\end{tabular*}
\end{table*}

The BER results in Table~\ref{tab:joint}.A place FP11 and FP12 broadly in the range of INT15 and INT16. Across the three architectures, the floating-point implementations draw up to 43.4\% less power than their fixed-point counterparts at their respective $f_{\max}$. In the fully parallel FFT, FP11 uses 14.4\% less power and 6.9\% less energy per transform than INT15, with 57.6\% more cell area. FP12 uses 10.2\% less power than INT16, with nearly the same energy per transform and 76.9\% more cell area.
Only the fully parallel FFT meets the throughput requirements of the \SI{128}{\giga\bit\per\second} link given in Table~\ref{tab:fft_throughput}.

\subsection{Custom Arithmetic versus Adapted FPnew FPU}

The PULP Platform's FPnew supports standard and custom floating-point formats \cite{b3_fpnew}. It provides a reference for assessing the cost of general-purpose floating-point arithmetic in an FFT. We extracted the addition, subtraction, and multiplication functions from FPnew's fused multiply--add datapath and adapted them to the combinational interfaces of our custom operators. The adaptation supports the FP11 and FP12 encodings and we aligned rounding, exponent bias and overflow handling. We substituted the adapted operators into the MDF2 and MDF4 FFTs and
applied the same synthesis and P\&R flow.

\begin{table}[!t]
\caption{Post-layout comparison of FFT implementations with our custom and FPnew arithmetic operators.}
\label{tab:custom-fpnew}
\centering
\footnotesize
\setlength{\tabcolsep}{3pt}
\begin{tabular*}{\columnwidth}{@{\extracolsep{\fill}}lrrrr@{}}
\toprule
\multirow{2}{*}{\shortstack[l]{\textbf{Architecture}\\Metric}}
& \multicolumn{2}{c}{\textbf{Custom (Ours)}}
& \multicolumn{2}{c}{\textbf{FPnew \cite{b3_fpnew}}}\\
\cmidrule(lr){2-3}\cmidrule(lr){4-5}
& FP11 & FP12 & FP11 & FP12\\
\midrule
\multicolumn{5}{@{}l}{\textbf{MDF2}}\\
Cell area (mm$^2$)               & 0.0384 & 0.0445 & 0.0877 & 0.0973\\
$f_{\max}$ (MHz)                 &  433.3 &  439.6 &  358.9 &  347.1\\
Power at $f_{\max}$ (mW)         &  11.25 &  12.05 &  55.36 &  82.58\\
Throughput ($10^6$ transforms/s) &   3.39 &   3.43 &   2.80 &   2.71\\
Energy (nJ/transform)           &   3.32 &   3.51 &  19.74 &  30.45\\
\midrule
\multicolumn{5}{@{}l}{\textbf{MDF4}}\\
Cell area (mm$^2$)               & 0.0631 & 0.0762 & 0.1387 & 0.1545\\
$f_{\max}$ (MHz)                 &  364.6 &  355.1 &  289.0 &  278.3\\
Power at $f_{\max}$ (mW)         &  16.51 &  18.46 & 104.79 & 152.86\\
Throughput ($10^6$ transforms/s) &   5.70 &   5.55 &   4.52 &   4.35\\
Energy (nJ/transform)           &   2.90 &   3.33 &  23.21 &  35.15\\
\bottomrule
\end{tabular*}
\end{table}

Table~\ref{tab:custom-fpnew} shows that, across both architectures and formats, the custom implementations use 51--56\% less cell area and achieve 21--28\% higher $f_{\max}$ than their FPnew counterparts. At their respective $f_{\max}$, they draw 80--88\% less power and consume 83--91\% less energy per transform. The largest energy reduction occurs for MDF4 with FP12, where energy per transform falls from 35.15 to 3.33~nJ and throughput increases from 4.35 to 5.55~million transforms per second.
The post-layout differences can be attributed in part to the more complex addend alignment and normalization logic retained in the adapted FPnew datapath. The custom operators simplify these functions for butterfly additions and twiddle multiplications. 

\subsection{Communication Accuracy of GPU-native Number Formats}
\begin{figure*}[!t]
  \centering
  \begin{subfigure}[t]{0.47\textwidth}
    \centering
    \includegraphics[width=\linewidth]{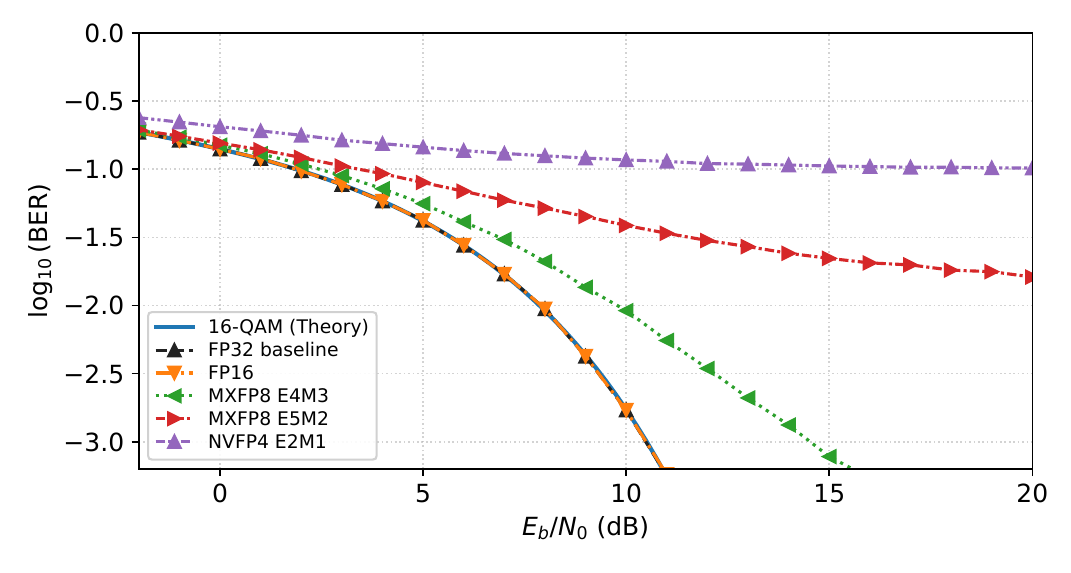}
    \caption{16-QAM}
    \label{fig:gpu_ber_16qam}
  \end{subfigure}\hfill
  \begin{subfigure}[t]{0.47\textwidth}
    \centering
    \includegraphics[width=\linewidth]{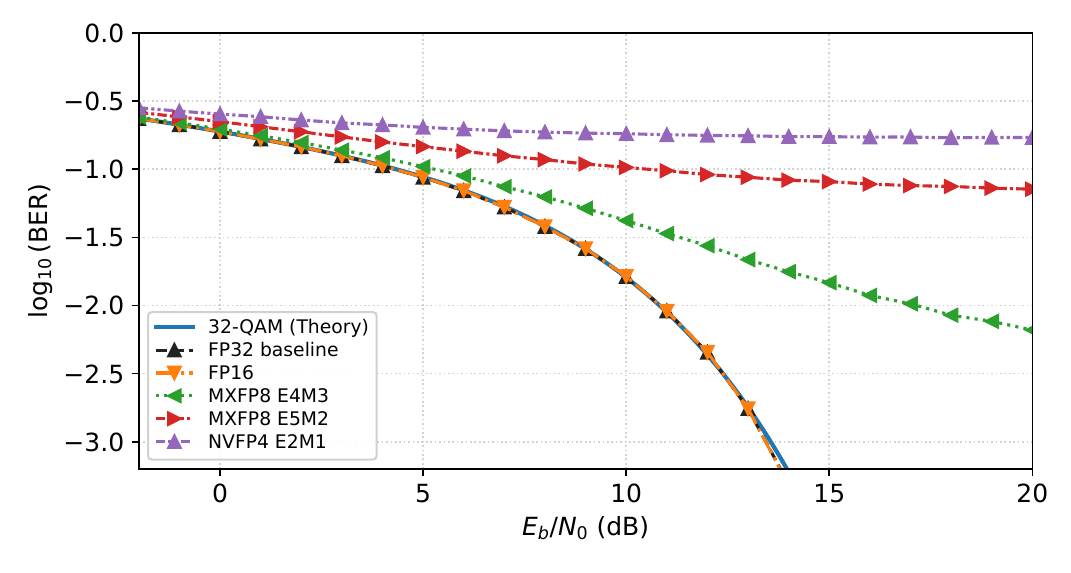}
    \caption{32-QAM}
    \label{fig:gpu_ber_32qam}
  \end{subfigure}

  \caption{BER versus $E_b/N_0$ for GPU number formats.}
  \label{fig:gpu_ber}
\end{figure*}

Radio access networks use GPU acceleration for 5G and 6G physical-layer processing, including OFDM \cite{b14_aerial}. GPU FFT implementations already support low-precision floating-point formats like FP16 \cite{b15_cufftdx,b16_tcfft}. Furthermore, NVIDIA Blackwell GPUs offer MXFP8 (E4M3, E5M2) and NVFP4 (E2M1), two block-scaled formats for transformer workloads \cite{b17_nvidia_fp8_primer}. Shared scaling factors adapt the representable range to each block, while the element significand limits its numerical resolution.

We use our proposed framework to evaluate how these formats in FFT/IFFT implementations affect the OFDM link quality. Fig.~\ref{fig:gpu_ber} compares BER versus $E_b/N_0$ against FP32 for 16- and 32-QAM. FP16 closely tracks FP32 for both modulation orders, consistent with the earlier FP11 and FP12 results. MXFP8 (E4M3) is a candidate for 16-QAM when the link can tolerate an $E_b/N_0$ penalty. At 32-QAM, BER departs more strongly from FP32 as $E_b/N_0$ increases. MXFP8 (E5M2) and NVFP4 generally exhibit more pronounced BER floors as their shorter mantissas yield coarser quantization.

\section{Lessons Learned \& Conclusion}

The adoption of reduced-precision floating-point arithmetic in ML motivates a re-evaluation of number formats for classical DSP. In this paper, we extended our earlier format-fitting methodology \cite{b2_prior} to jointly consider number formats, arithmetic units, and hardware architectures under application and implementation constraints. The case study on FFT cores in optical OFDM transceivers yielded three lessons:

\begin{enumerate}[
  label=\arabic*),
  labelindent=0pt,
  leftmargin=*,
  labelsep=0.35em
]
  \item \textbf{Low-precision floating-point formats are beneficial for DSP.}
  In the optical OFDM case study, fitted FP11/12 achieved BER comparable to that of 15--16-bit fixed-point formats. The partially and fully parallel designs confirmed the power savings observed in our earlier SDF FFT study \cite{b2_prior}. The SDF FFT study also found area savings, whereas the parallel floating-point designs incurred an area overhead that grew with the degree of parallelism. The floating-point designs generally consumed less energy per transform. 

  \item \textbf{Hardware architectures and number formats must be evaluated jointly.} 
  The kernel architecture determines whether a number format meets the application requirements. In our case study, only the fully parallel FFT achieved the throughput required by the 128~Gbit/s link. The arithmetic-unit architecture also affects hardware efficiency for a given format. Our FFT-specific operators reduced cell area by 51--56\% and energy per transform by 83--91\% relative to the state-of-the-art FPnew operators.

  \item \textbf{Low-precision GPU formats can be viable for DSP.}
  In the FFT/IFFT simulations, FP16 closely tracks the FP32 BER for 16- and 32-QAM. MXFP8 (E4M3) is a candidate for 16-QAM when the link can accommodate an $E_b/N_0$ penalty. This motivates evaluating multi-precision FFTs for GPUs that retain wider formats in phases sensitive
  to quantization.
\end{enumerate}

The proposed framework enables designers to select number formats, arithmetic units, and kernel architectures jointly by relating their post-layout PPA to application-level metrics.

Future work will extend the method to other number systems, such as logarithmic and Unum formats. We also plan to measure throughput and energy on GPUs, and identify formats suitable for integration into RISC-V processor architectures.

\end{document}